# Effect of Relaxation Time on Nonlinear Energy Absorption During FLASH-Like Deposition

Bo-Rong Lin
Independent Researcher, Penghu, Taiwan
horatio3424@outlook.com

## Abstract

While FLASH radiotherapy provides effective tumor control and spares normal tissue, the detailed mechanisms underlying this selectivity remain unclear. This study extended a minimal diffusion-absorption model by introducing energy relaxation. We then examined how the delayed material response affects the spatial distribution of energy during FLASH-like deposition. Finite-difference simulations showed that relaxation time can substantially alter energy transport from the source region to the surrounding unexposed region, with different outcomes under two nonlinear absorption models. In the threshold-dependent Sigmoid model, increasing relaxation time generally lowered relative energy reduction by reducing temporal overlap between high local energy and high absorption. In the non-monotonic Exponential-peak model, an intermediate relaxation time produced the highest relative energy reduction by preventing rapid overshooting and keeping local relaxed energy near the peak-absorption range for a longer duration. When relaxation times were varied independently in the source and surrounding regions, energy redistribution under the Sigmoid model was influenced mainly by relaxation in the source region, whereas under the Exponential-peak model it was sensitive to relaxation in both regions. These results show that the effect of relaxation on spatial energy distribution depends on how the absorption coefficient changes with local relaxed energy and on the relaxation times in different regions. Future work could extend the model to multi-pulse deposition to determine how relaxation between successive pulses affects energy redistribution.

# I. Introduction

FLASH radiotherapy delivers radiation at an extremely high dose rate over a very short period. Studies have shown that this technique can reduce damage to normal tissue without compromising tumor control, a phenomenon known as the FLASH effect[1-4]. However, the mechanisms underlying this tissue-sparing effect remain unclear. Existing evidence suggests that the FLASH effect arises from a complex interplay of physical[5], chemical[6-10], and biological[11-13] factors. Despite extensive work on the chemical and biological mechanisms, few studies have examined the phenomenon from a physical perspective. In a previous study[14], we proposed a two-dimensional phenomenological model showing that nonlinear energy absorption can reduce the total energy deposited within a given spatial region, a behavior qualitatively analogous to the normal-tissue sparing observed in FLASH radiotherapy. Our initial model assumed that the energy absorption coefficient responds immediately to changes in local energy. In the current study, we adapted the well-established concept of energy relaxation from condensed matter physics[15-17] and assumed that the material response varies over time. Essentially, the absorption coefficient depends on the local relaxed energy, which gradually approaches the instantaneous local energy, such that it retains the influence of the recent energy history of the material. Simulations showed that the final energy distribution depends largely on whether the timing of high energy absorption coincides with periods of high local energy. It also depends on how quickly energy relaxes in the various spatial regions.

## II. Material and methods

The model in the current study is an extension of the minimal 2D diffusion–absorption framework described in our previous work[14]. Briefly, the computational domain ($\Omega$) is an energy-absorbing material measuring 250×250 pixels ($\Delta x=\Delta y=1$ a.u.) with periodic boundary conditions. With the spatial vector $\boldsymbol{r} = (x,y)$ measured from the domain center, $\Omega$ contains a central circular source region $\Omega_1$ ($|\boldsymbol{r}| \leq 70$) surrounded by a concentric annular region $\Omega_2$ ($70 < |\boldsymbol{r}| \leq 100$). The governing equations[18,19] below are discretized spatially with a five-point central-difference scheme and integrated in time using an explicit forward Euler method ($\Delta t=0.05$ a.u. for 8000 steps). To represent energy relaxation, the model introduces a local relaxed energy, $U(\boldsymbol{r},t)$, which determines the dynamic absorption coefficient $\alpha(U)$ and evolves over time. The coupled governing equations are as follows:

$$\frac{\partial E(\boldsymbol{r},t)}{\partial t} = \nabla \cdot \left(D\nabla E(\boldsymbol{r},t)\right) - A(\boldsymbol{r},t) + S(\boldsymbol{r},t), \tag{1}$$

$$\frac{\partial U(\boldsymbol{r},t)}{\partial t} = \frac{E(\boldsymbol{r},t) - U(\boldsymbol{r},t)}{\tau_U}, \tag{2}$$

where $E(\boldsymbol{r},t)$ refers to the instantaneous local energy, $D$ is the energy diffusion coefficient, set to unity across the entire material, $A(\boldsymbol{r},t)$ acts as the energy absorption term, $S(\boldsymbol{r},t)$ is a term for the external energy source applied only to the central region $\Omega_1$, and $\tau_U$ is the characteristic relaxation time, which may be a constant or a spatially dependent function, $\tau_U(\boldsymbol{r})$. When $\tau_U=0$, the response is instantaneous and $U(\boldsymbol{r},t)=E(\boldsymbol{r},t)$. The energy absorption term is given as follows:

$$A(\boldsymbol{r},t) = \alpha\left(U(\boldsymbol{r},t)\right)E(\boldsymbol{r},t), \tag{3}$$

where the dynamic absorption coefficient $\alpha(U)$ consists of a background term $\alpha_0$ and an energy-dependent nonlinear term. As shown in Fig. 1, we apply two phenomenological models to describe the dynamic absorption coefficient $\alpha(U)$: Sigmoid and Exponential-peak.

The Sigmoid model[20] is used to simulate a smooth and continuous threshold-dependent dynamic absorption coefficient:

$$\alpha(U) = \alpha_0 + \alpha_{\text{max}} \frac{1}{1 + e^{-\beta(U-E_{\text{th}})}}, \tag{4}$$

where $\alpha_{\text{max}}$ indicates the maximum additional absorption, $\beta$ is the steepness of the curve, and $E_{\text{th}}$ indicates the characteristic threshold energy. $\alpha(U)$ exhibits a sharp transition around $E_{\text{th}}$, increasing from a background value of 0.05 a.u. to a saturation value of 0.1 a.u.

The Exponential-peak model represents a non-monotonic response in which $\alpha(U)$ reaches its maximum value at $U = E_{\mathrm{th}}$ and decays back toward the background value at higher energies:

$$\alpha(U) = \alpha_0 + \alpha_{\max} \left(\frac{U}{E_{\mathrm{th}}}\right) \exp\left(1 - \frac{U}{E_{\mathrm{th}}}\right). \tag{5}$$

In accordance with the setup established in our previous work[14], we compare two temporally distinct energy deposition schemes delivering an identical total incident energy: a low-intensity continuous source (CONV-like, $S_{\text{CONV-like}}=10$ a.u., 0 to 3000 steps, $T_{\text{CONV-like}}=3000 \cdot \Delta\mathrm{t}$) and a high-intensity rapid burst (FLASH-like, $S_{\text{FLASH-like}}=150$ a.u., 0 to 200 steps, $T_{\text{FLASH-like}}=200 \cdot \Delta\mathrm{t}$). Over the total simulation duration $T=8000 \cdot \Delta\mathrm{t}$, the total absorbed energy within each region $\Omega_i$ ($i=1,2$) is calculated as follows:

$$E_{\mathrm{total},\Omega_i} = \iint_{\Omega_i} \int_0^T A(\boldsymbol{r}, t) dt \, d^2\boldsymbol{r}. \tag{6}$$

To quantify the energy burden on the surrounding region $\Omega_2$, we compute the relative energy reduction (RER), as follows:

$$\mathrm{RER} = \left(1 - \frac{E_{\mathrm{total},\Omega_2}^{\text{FLASH-like}}}{E_{\mathrm{total},\Omega_2}^{\text{CONV-like}}}\right) \times 100\%, \tag{7}$$

where a higher positive RER value indicates a more pronounced suppression of the energy burden on $\Omega_2$. All simulations are initialized using $E(\boldsymbol{r},0)=U(\boldsymbol{r},0)=0$. The fixed parameters are summarized in Table 1. All other details of the numerical implementation follow the procedures reported in the previous paper[14].

Table 1. Fixed parameters used in the numerical simulations.

| Parameter | Description | Active Domain | Value |
| --- | --- | --- | --- |
| $D$ | Energy diffusion coefficient | $\Omega$ | 1 (a.u.) |
| $\alpha_0$ | Background absorption | $\Omega$ | 0.05 (a.u.) |
| $\alpha_{\mathrm{max}}$ | Maximum additional absorption | $\Omega$ | 0.05 (a.u.) |
| $\beta$ | Transition steepness | $\Omega$ | 0.05 $(\text{a.u.})^{-1}$ |
| $E_{\mathrm{th}}$ | Characteristic threshold energy | $\Omega$ | 250 (a.u.) |

# III. Results

Figure 2 summarizes the influence of relaxation dynamics on energy redistribution. When using the Sigmoid model, the relative energy reduction (RER) remains positive throughout the investigated range, gradually decreasing as the relaxation time constant increases. When using the Exponential-peak model, the behavior differs markedly. RER is negative for small relaxation times, indicating that the energy burden in the surrounding region is higher under the FLASH-like scheme than under the CONV-like scheme. RER rises rapidly as the relaxation time increases, reaching a maximum under intermediate $\tau_U$ values, and then gradually decreasing under larger $\tau_U$ values. These different trends suggest that the effect of relaxation depends on how the absorption coefficient varies with local relaxed energy, rather than on the relaxation process alone.

As shown in Fig. 3, we sought to elucidate the origin of the overall decrease observed in the Sigmoid model by examining the temporal evolution of local energy, local relaxed energy, and dynamic absorption coefficient at a representative location within the central circular region ($|\boldsymbol{r}| = 65$, adjacent to the $\Omega_1/\Omega_2$ interface at $|\boldsymbol{r}| = 70$). Increasing $\tau_U$ delayed the response of the local relaxed energy and reduced its peak value, shifting the maximum of $U(t)$ from step 200 at $\tau_U = 0$ to step 409 at $\tau_U = 25$. This also increased the time that $U$ remained above the characteristic threshold energy from 396 steps to 561 steps. This prolonged above-threshold interval maintained the absorption coefficient near its maximum value for a longer duration. Nonetheless, the results in Table 2 show that the amount of energy that is absorbed does not depend only on how long the threshold condition is satisfied. It also depends on whether the period of high absorption coincides with high local energy. At $\tau_U = 5$, the delayed absorption maintained considerable overlap with the high-energy phase, resulting in the largest excess nonlinear absorption (11,137) and the highest weighted mean absorption coefficient (0.08625). When $\tau_U$ was further increased to 25, the $\alpha(U)$ value at peak $E(\mathrm{t})$ (step 200) remained near its background level (0.05725) and threshold crossing was delayed until step 222, by which time the energy deposition had ceased. This indicates that increased absorption occurred only after a considerable fraction of the local energy had already dissipated. As a result, the excess nonlinear absorption decreased to 8,903, despite the fact that $U$ exceeded the threshold for a longer duration. This interpretation is further supported by an increase in cumulative energy exposure from 307,238 at $\tau_U = 5$ to 348,713 at $\tau_U = 25$, which indicates that delayed absorption allows energy to persist locally for a longer period. Although the local total absorption remained nearly unchanged (26,499 at $\tau_U = 5$ to 26,339 at $\tau_U = 25$), an extended relaxation time changed the timing of the absorption. Under longer relaxation times, the period of high absorption was less closely aligned with the period of highest local energy. This allowed more of the energy to persist near the $\Omega_1/\Omega_2$ boundary and diffuse outward into $\Omega_2$, thereby lowering RER. These results suggest that RER decreases under longer relaxation times because the period of high absorption no longer coincides with the period of highest local energy. The key point is that, for the Sigmoid response, the state of high absorption continues after the threshold is exceeded. Consequently, the effect of nonlinear absorption on energy distribution depends primarily on when the enhanced absorption occurs relative to changes in local energy.

The Exponential-peak model is driven by an entirely different mechanism. As shown in Fig. 4, increasing $\tau_U$ delayed the evolution of $U(t)$ and lowered its peak value; however, in this case, the delayed response prevented the local relaxed energy from rapidly overshooting the optimal absorption region centered around $E_{\mathrm{th}}$. For $\tau_U = 0$, the local relaxed energy quickly exceeded the threshold, causing the absorption coefficient to move away from its maximum response soon after energy deposition began. By the time $E(\mathrm{t})$ reached its peak at step 200, the absorption coefficient had decreased to 0.05982. For small $\tau_U$, rapid overshoot reduced the absorption coefficient during the period of high local energy, such that less energy was absorbed within $\Omega_1$ under the FLASH-like scheme than under the CONV-like scheme, leading to the negative RER shown in Fig. 2. As $\tau_U$ increased, $U(t)$ changed more gradually, spending more time within the energy range of maximum absorption, thereby increasing $\alpha(U)$ at peak $E(\mathrm{t})$ to 0.08007 at $\tau_U = 5$ and 0.09879 at $\tau_U = 25$ (see Table 3). Although the cumulative energy exposure decreased from 330,307 at $\tau_U = 0$ to 285,553 at $\tau_U = 25$, we observed an increase in total absorption from 25,559 to 26,448. Similarly, the excess nonlinear absorption increased from 9,044 to 12,170, while the weighted mean absorption coefficient increased from 0.07738 to 0.09262. The longer delays in the Sigmoid model ultimately weaken the nonlinear absorption effect, whereas a moderate delay in the Exponential-peak model allows the system to remain closer to the optimal absorption window. This suggests that the amount of energy that is absorbed depends on both the magnitude of the local energy and when the local relaxed energy reaches the range associated with high absorption.

The Sigmoid and Exponential-peak models provide two distinct mechanisms to explain how relaxation can influence energy absorption. In the Sigmoid model, excessively long relaxation times reduce the overlap between elevated absorption and high local energy, leading to weaker nonlinear absorption and lower RER values. In the Exponential-peak model, the slowed evolution of $U(t)$ under moderate relaxation times allows the system to remain near the peak-absorption region for a longer period, resulting in higher absorption and higher RER values. These findings indicate that the effect of relaxation on energy redistribution depends mainly on how the delay changes the relative timing between high local energy and the high absorption state.

Although the results in Figs. 3 and 4 deal with a single representative location, it is likely that the corresponding changes in absorption efficiency influence energy transport throughout the entire domain. Thus, it is important to consider how energy redistribution is jointly affected by relaxation in the source and surrounding regions. To address this issue, the relaxation time constant was allowed to vary spatially as $\tau_U(\boldsymbol{r})$, with $\tau_1$ assigned to the central region $\Omega_1$ and $\tau_2$ assigned to the surrounding region ($|\boldsymbol{r}| > 70$, encompassing the concentric annular region $\Omega_2$). The corresponding RER heatmaps in Fig. 5 revealed that the influence of relaxation dynamics on energy redistribution depends on the spatial location as well as the form of the nonlinear absorption response. The RER heatmap of the Sigmoid model in Fig. 5(a) presents a nearly vertically stratified pattern, indicating that the overall energy redistribution is governed primarily by the relaxation time in the source region ($\tau_1$), while the relaxation time in the surrounding region ($\tau_2$) has only a minor effect.

As $\tau_1$ increased, RER decreased monotonically over nearly the entire parameter space. This suggests that the rapid increase in absorption in the source region is the dominant factor determining the outward diffusion of energy. When $\tau_1$ is small, the local relaxed energy closely follows the instantaneous local energy. The resulting rapid increase in the absorption coefficient allows the absorption of more energy within $\Omega_1$. Increasing $\tau_1$ delays the onset of nonlinear energy absorption, allowing more energy to leave the source region before the absorption coefficient rises substantially. This increases the energy burden in $\Omega_2$ and decreases RER. The weak dependence on $\tau_2$ suggests that relaxation in the surrounding region has little effect on energy redistribution under the Sigmoid model. In $\Omega_2$, the local energy generally remains below Eth, such that $\alpha(U)$ remains close to the background value $\alpha_0$, regardless of $\tau_2$.

The Exponential-peak model presents markedly different behavior. The RER heatmap in Fig. 5(b) shows a distinct ridge of high positive values at intermediate $\tau_1$, rather than a monotonic trend. This indicates that there must be a relaxation timescale that optimizes energy reduction in the surrounding region. Under the Sigmoid model, larger absorption coefficients are always associated with higher local relaxed energies; however, the Exponential-peak response reaches its maximum within a finite energy window centered around the characteristic threshold energy. A very small $\tau_1$ causes the local relaxed energy to increase rapidly and quickly pass through this optimal range, thereby reducing the time spent in the maximum absorption state. An excessively large $\tau_1$ greatly delays the response, such that strong absorption does not occur until after much of the deposited energy has already diffused away. Intermediate $\tau_1$ values keep the local relaxed energy close to the peak-absorption region for a longer period, during which substantial local energy is still available, resulting in the highest RER values.

Another notable feature of the Exponential-peak model is its relatively high sensitivity to $\tau_2$, indicating that relaxation in the surrounding region has a stronger influence on RER. This is particularly evident along the high-RER ridge at intermediate $\tau_1$, where increasing $\tau_2$ further increases RER. In $\Omega_2$, local energy levels generally fall on the low-energy (i.e., rising) side of the Exponential-peak curve (see Fig. 1). As a result, increasing $\tau_2$ slows the response of $U$ as energy diffuses into $\Omega_2$, delaying the increase in nonlinear absorption. Under FLASH-like deposition, this delay reduces the energy gradient across the $\Omega_1/\Omega_2$ boundary and limits outward diffusion from $\Omega_1$ into $\Omega_2$, thereby reducing the total amount of energy that is absorbed within $\Omega_2$ and increasing RER. This is an indication that relaxation dynamics within $\Omega_2$ can influence not only local absorption but also the overall redistribution process.

These results show that the effect of relaxation in each region depends on how the absorption coefficient varies with local relaxed energy. For threshold-dependent responses such as the Sigmoid model, energy redistribution is controlled predominantly by dynamics in the source region. For non-monotonic responses such as the Exponential-peak model, energy reduction depends on the balance between energy delivery and the rate of relaxation in both $\Omega_1$ and $\Omega_2$. As shown in Fig. 5, high RER generally occurs when $\tau_1 < \tau_2$. Under the Sigmoid model, this pattern appears when $\tau_1$ is small. Under the Exponential-peak model, this pattern occurs when $\tau_1$ is an intermediate value and $\tau_2$ is larger. This observation also qualitatively resembles the relaxation time contrast recently proposed in a theoretical study[21] for structurally disordered tumor versus more ordered normal tissues, though arising here from diffusion-absorption transport rather than local carrier kinetics. Whether this qualitative similarity extends beyond idealized models to real-world systems has yet to be confirmed through theoretical and experimental studies.

# IV. Conclusion

This study extended a nonlinear diffusion-absorption model to include energy relaxation and examined how the delayed response affects energy redistribution during FLASH-like deposition. The effect of relaxation was shown to differ between two nonlinear absorption models. In the Sigmoid model, increasing the relaxation time delayed the increase in energy absorption, thereby allowing more of the energy to leave the source region, leading to a reduction in RER. In the Exponential-peak model, an intermediate relaxation time kept the system close to the peak-absorption range for a longer duration, resulting in the highest RER. When the relaxation time was allowed to vary between the source and surrounding regions, further differences between the two models were revealed. The Sigmoid response was influenced mainly by relaxation in the source region, whereas the Exponential-peak response was sensitive to relaxation in both regions. These results show that the effect of relaxation on energy redistribution depends on how the absorption coefficient changes with local relaxed energy and on whether the delayed response occurs primarily in the source region, the surrounding region, or both. The present model is purely phenomenological. It is not intended to quantitatively reproduce the behavior of specific biological tissues. However, it provides a simple framework for examining how relaxation and nonlinear absorption together affect the spatial transport of energy. Future work could extend the model to multi-pulse deposition in order to determine how relaxation between successive pulses affects the energy distribution.

# Author Declarations:

## Data Availability:

The data that support the findings of this study are available within the article.

## Conflict of Interest:

The author has no conflicts to disclose.

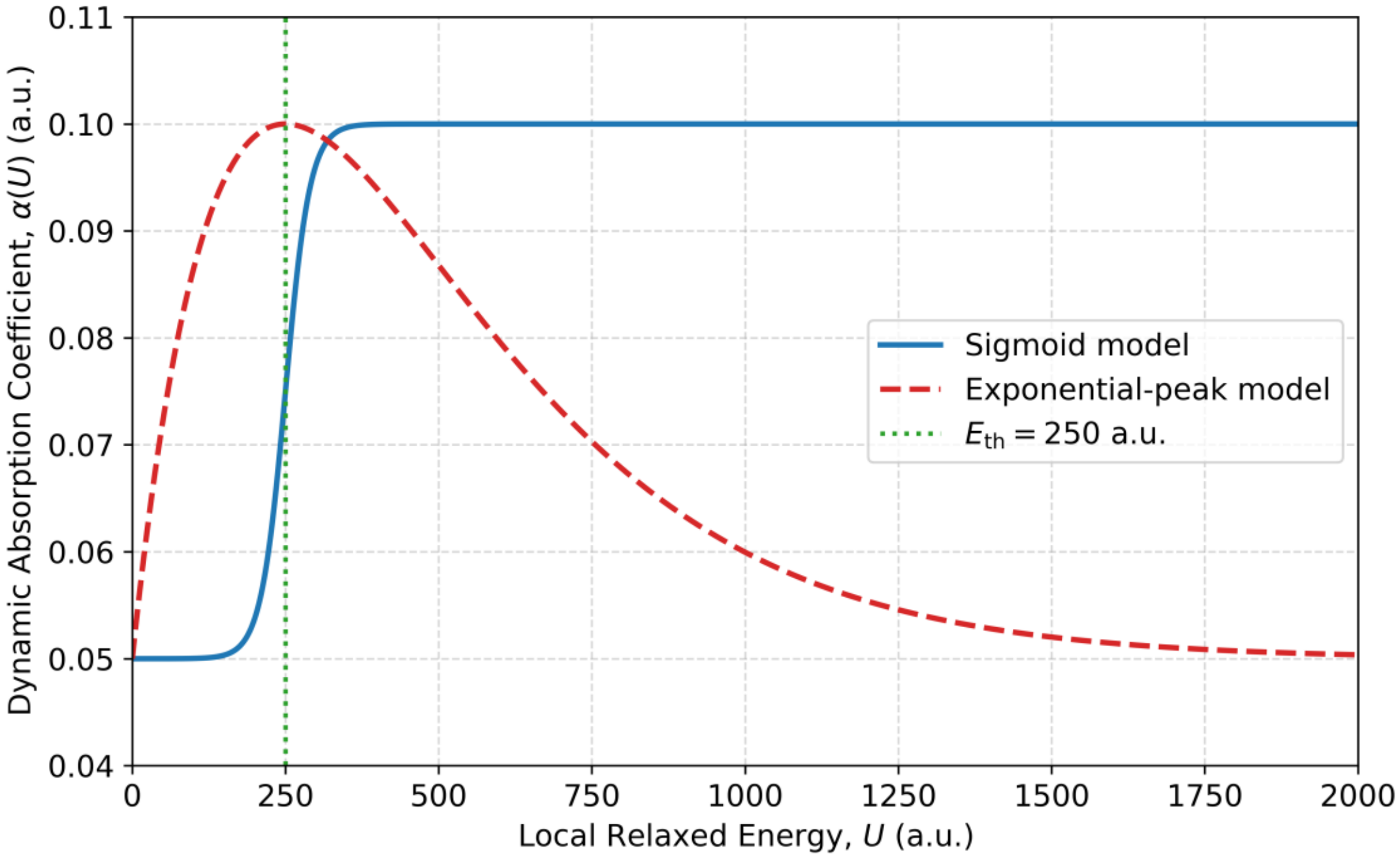

Fig. 1. Dynamic absorption coefficient $\alpha(U)$ as a function of local relaxed energy $U$ under the Sigmoid and Exponential-peak models. For the Sigmoid model (blue solid line), $\alpha(U)$ exhibits a sharp transition around the characteristic threshold energy $E_{th}=250$ a.u. (vertical green dotted line), increasing from a background of 0.05 a.u. to a saturation plateau of 0.1 a.u. For the Exponential-peak model (red dashed line), $\alpha(U)$ rises rapidly to a peak value of 0.1 a.u. at $U=E_{th}$ (250 a.u.) before decaying back toward the background of 0.05 a.u. at higher energies.

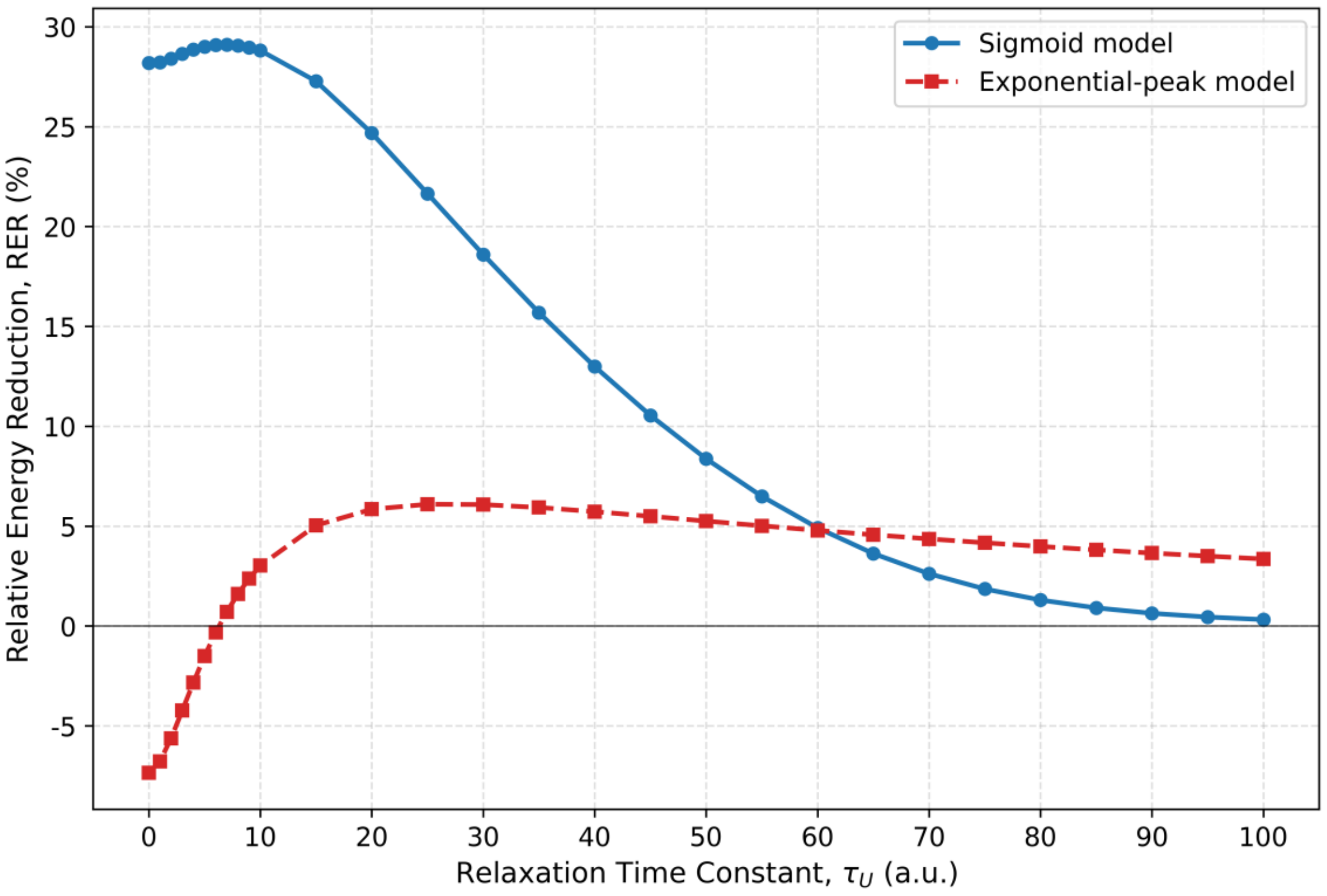

Fig. 2. Relative energy reduction (RER) as a function of relaxation time constant $\tau_U$ comparing Sigmoid and Exponential-peak models. For the Sigmoid model (blue solid line with circles), RER generally decreased but remained positive as $\tau_U$ increased. For the Exponential-peak model (red dashed line with squares), RER increased from negative values at small $\tau_U$ to positive peak values at an intermediate $\tau_U$, before gradually decreasing at larger $\tau_U$.

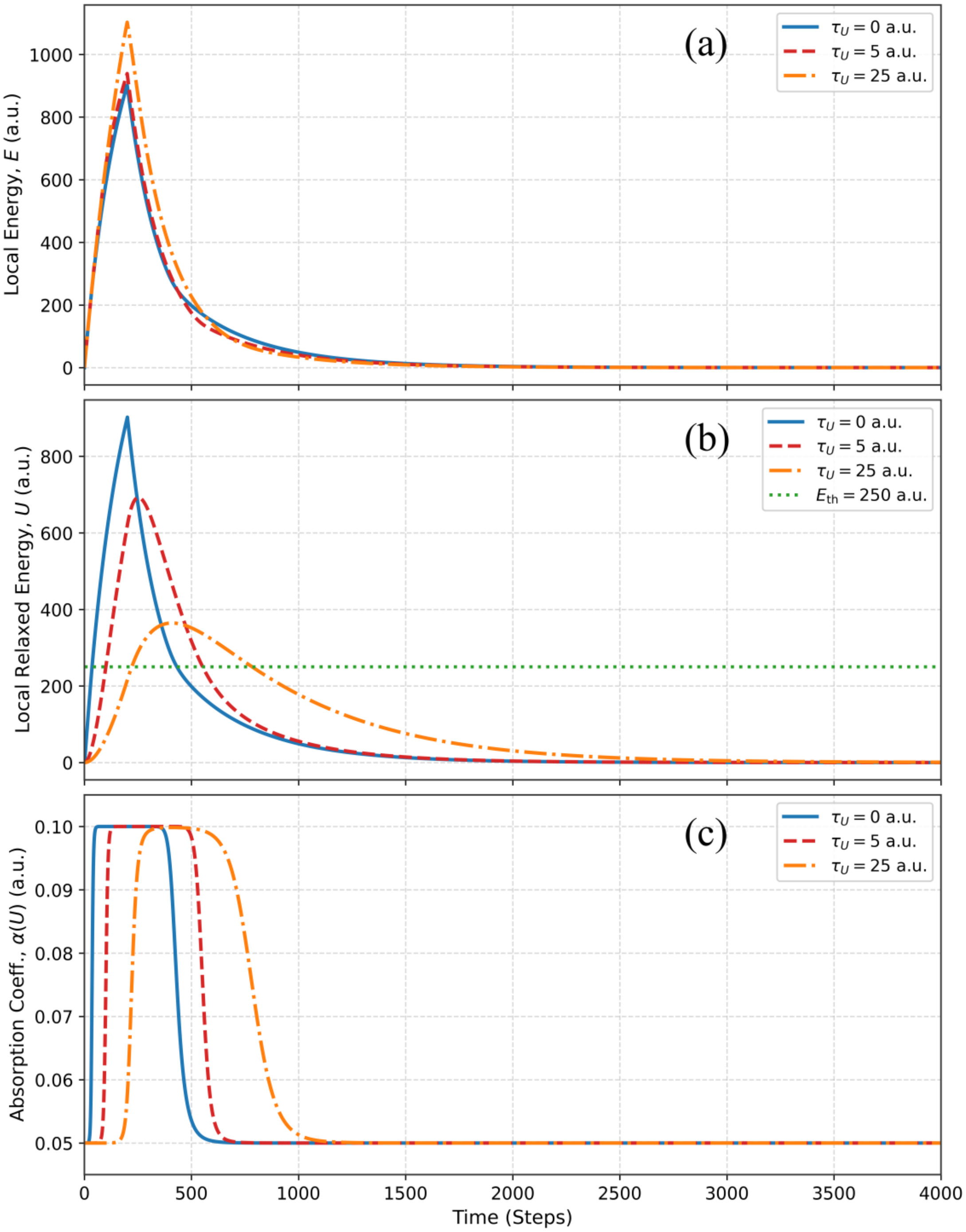

Fig. 3. Temporal evolution of (a) local energy $E$; (b) local relaxed energy $U$; and (c) dynamic absorption coefficient $\alpha(U)$ under the Sigmoid model at a representative location ($|\boldsymbol{r}| = 65$) within $\Omega_1$. Results are shown for the first 4000 time-steps for $\tau_U$ = 0, 5, and 25 a.u. The horizontal line in (b) indicates the characteristic threshold energy $E_{\text{th}}$ = 250 a.u. When $\tau_U$ increased, the peak in $U$ was smaller and occurred later. Consequently, the period of elevated absorption was also delayed, such that it overlapped less with the period of high local energy.

Table 2. Energy and absorption-related quantities at a representative location ($|\boldsymbol{r}| = 65$) within $\Omega_1$ for the Sigmoid model.

| **Metric** | $\tau_U$ = 0 a.u. | $\tau_U$ = 5 a.u. | $\tau_U$ = 25 a.u. |
| --- | --- | --- | --- |
| Peak $E(t)$ (step) | 902.26 (step 200) | 938.94 (step 200) | 1102.82 (step 200) |
| Peak $U(t)$ (step) | 902.26 (step 200) | 692.33 (step 253) | 364.49 (step 409) |
| $\alpha(U)$ at peak $E$ | 0.10000 | 0.10000 | 0.05725 |
| $U(t) \geq 250$ interval (duration) | steps 35–431 (396) | steps 101–552 (451) | steps 222–783 (561) |
| Cumulative energy exposure, $\sum E(t)$ | 309,705 | 307,238 | 348,713 |
| Total absorption, $\sum \alpha(U)E(t)$ | 26,462 | 26,499 | 26,339 |
| Excess nonlinear absorption, $\sum(\alpha(U) - 0.05)E(t)$ | 10,977 | 11,137 | 8,903 |
| Weighted mean absorption, $\frac{\sum \alpha(U)E(t)}{\sum E(t)}$ | 0.08544 | 0.08625 | 0.07553 |

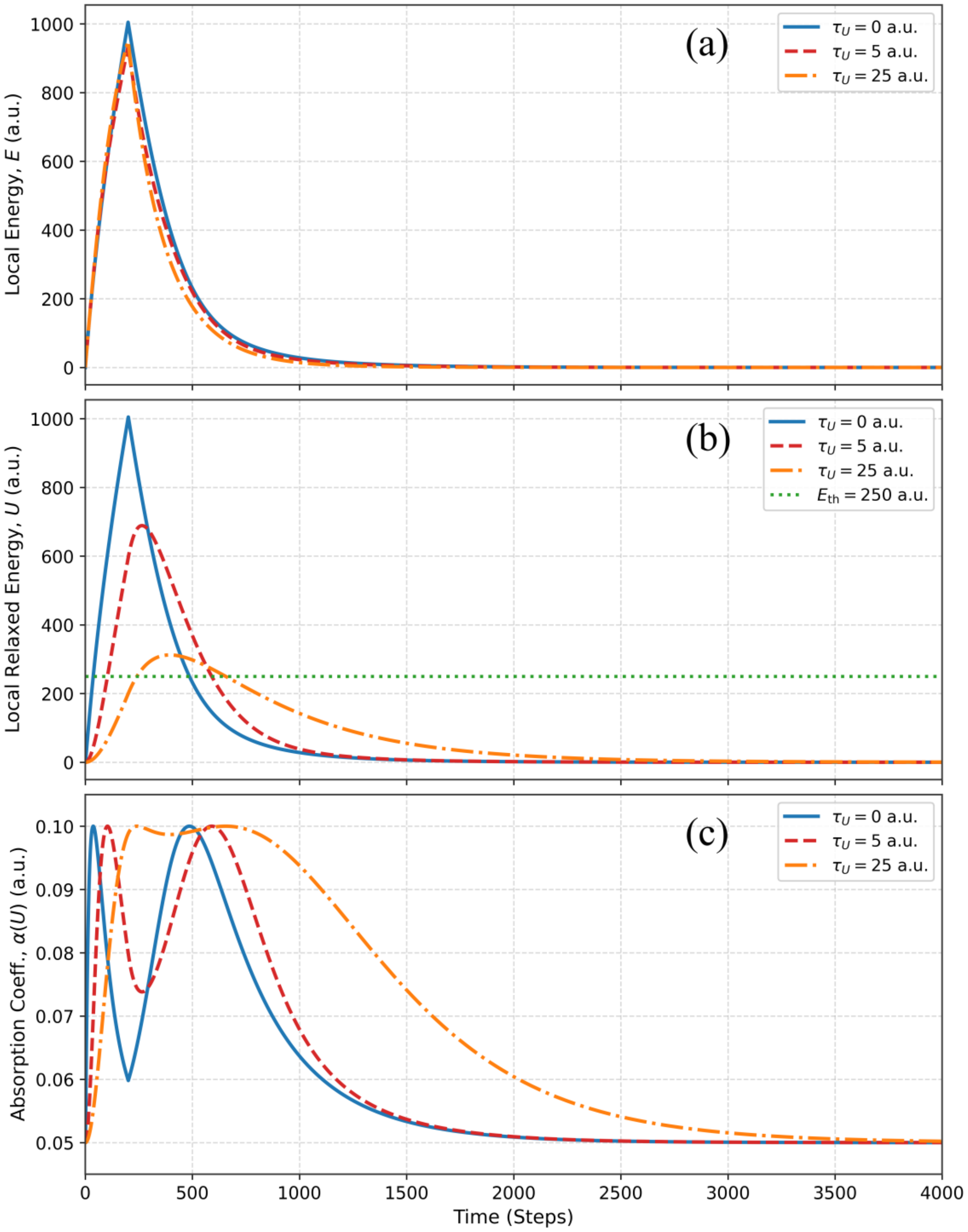

Fig. 4. Temporal evolution of (a) local energy $E$; (b) local relaxed energy $U$; and (c) dynamic absorption coefficient $\alpha(U)$ under the Exponential-peak model at a representative location ($|\boldsymbol{r}| = 65$) within $\Omega_1$. Results are shown for the first 4000 time-steps for $\tau_U$ = 0, 5, and 25 a.u. The horizontal line in (b) indicates the characteristic threshold energy $E_{\text{th}}$ = 250 a.u. Increasing $\tau_U$ slowed the rise of $U$ and reduced its peak, thereby preventing $U$ from rapidly overshooting while maintaining higher $\alpha(U)$ during the high-energy phase.

Table 3. Energy and absorption-related quantities at a representative location ($|\boldsymbol{r}| = 65$) within $\Omega_1$ for the Exponential-peak model.

| **Metric** | $\tau_U$ = 0 a.u. | $\tau_U$ = 5 a.u. | $\tau_U$ = 25 a.u. |
| --- | --- | --- | --- |
| Peak $E(t)$ (step) | 1004.68 (step 200) | 934.69 (step 200) | 949.68 (step 200) |
| Peak $U(t)$ (step) | 1004.68 (step 200) | 688.69 (step 265) | 312.27 (step 395) |
| $\alpha(U)$ at peak $E$ | 0.05982 | 0.08007 | 0.09879 |
| $U(t) \geq 250$ interval (duration) | steps 37–485 (448) | steps 104–590 (486) | steps 242–655 (413) |
| Cumulative energy exposure, $\sum E(t)$ | 330,307 | 307,506 | 285,553 |
| Total absorption, $\sum \alpha(U)E(t)$ | 25,559 | 25,947 | 26,448 |
| Excess nonlinear absorption, $\sum(\alpha(U) - 0.05)E(t)$ | 9,044 | 10,572 | 12,170 |
| Weighted mean absorption, $\frac{\sum \alpha(U)E(t)}{\sum E(t)}$ | 0.07738 | 0.08438 | 0.09262 |

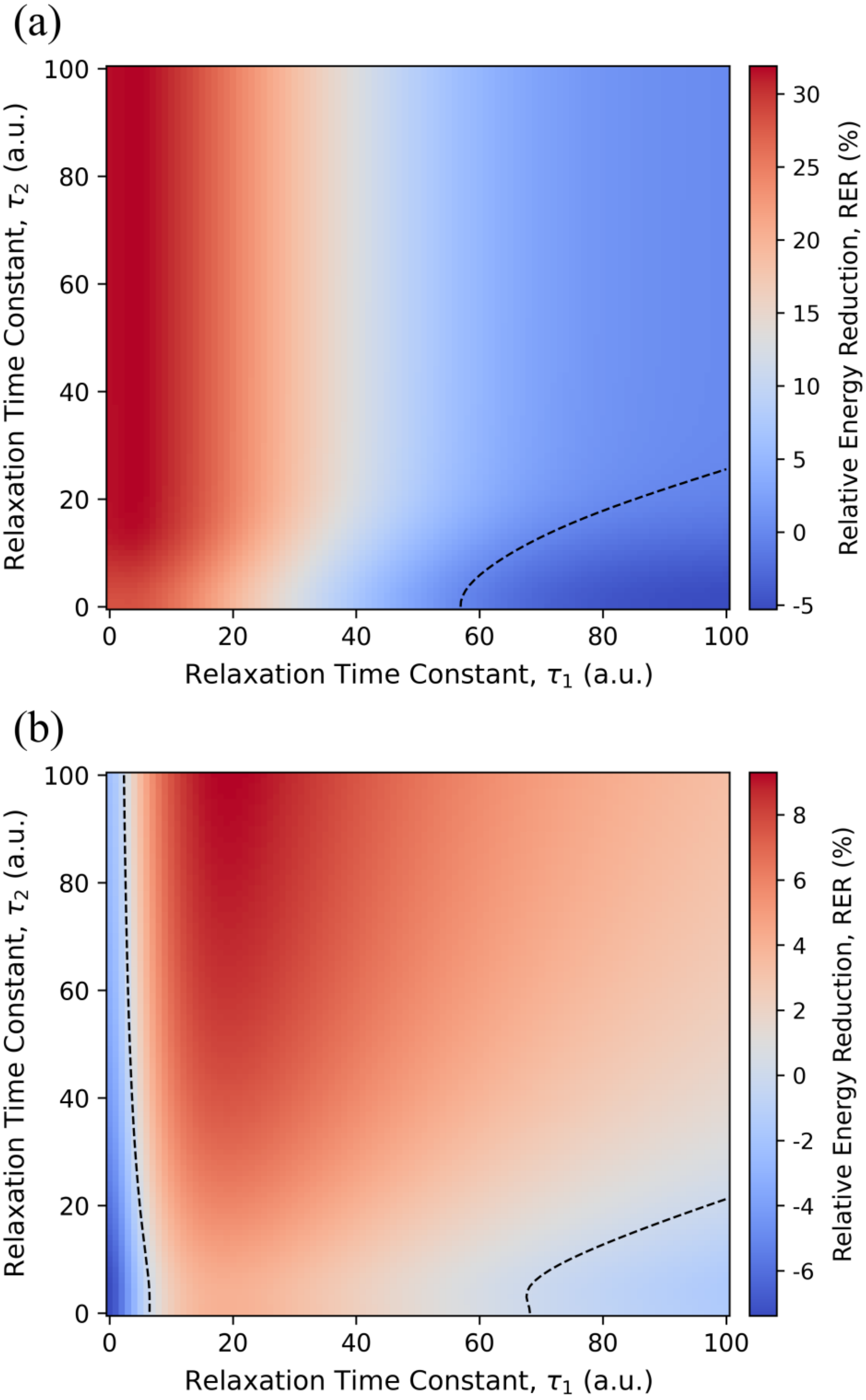

Fig. 5. Relative energy reduction (RER) heatmaps under a fixed total incident energy, with $T_{\text{FLASH-like}}$ and $T_{\text{CONV-like}}$ maintained at their previously defined values, for the (a) Sigmoid and (b) Exponential-peak models. The relaxation time constants $\tau_1$ ($|\boldsymbol{r}| \leq 70$, $\Omega_1$) and $\tau_2$ ($|\boldsymbol{r}| > 70$, covering the concentric annular region, $\Omega_2$) were varied between 0 and 100 a.u. The black dashed contour indicates RER = 0%.